\documentclass[lettersize,journal]{IEEEtran}
\ifCLASSOPTIONcompsoc
\usepackage[nocompress]{cite}
\else
\usepackage{cite}
\fi
\usepackage{algorithmic}
\usepackage{array, tabularray}
\usepackage{textcomp}

\usepackage{xcolor}
\usepackage{tikz}
\usetikzlibrary{external}
\usepackage{pgfplots}
\pgfplotsset{compat=1.18}
\usepackage{verbatim}
\usepackage{algorithm,amsbsy,amsmath,amsfonts,amssymb,epsfig,bbm,mathrsfs,multirow,amsthm,xcolor,cite}
    
\usepackage{epstopdf}
\usepackage[hidelinks]{hyperref}
\usepackage{graphicx,caption,subcaption}%for three figures side-by-side
\usepackage{setspace}
\usepackage[labelformat=simple]{subcaption}

\usepackage{amsmath,amssymb}
\usepackage{amsthm}

\PassOptionsToPackage{hyphens}{url}
\usepackage{url}

\usepackage{hyperref}
\hypersetup{
    colorlinks=true,
    linkcolor=blue,
    filecolor=magenta,      
    urlcolor=cyan,
    citecolor=blue,
    }

\newsavebox{\sfigbox}
\newcommand{\sfigure}[3][]{%
	\sbox{\sfigbox}{\includegraphics[trim=1px 5px 1px 5px,clip]{figures/#2.pdf}}%
	\begin{subfigure}[t]{\wd\sfigbox}
		\centering
		\usebox{\sfigbox}
		\caption{#3}
		\ifx\relax#1\relax\else\label{#1}\fi
	\end{subfigure}%
}

\begin{document}

\title{Privacy-Preserving Personalized Federated Learning for Cyberattack Detection in Blockchain Systems}

%\title{Tailored Drowsiness Detection: A Novel Framework for Drivers and Car Interiors}

\author{Tran Viet Khoa, Do Hai Son, Mohammad Abu Alsheikh, Yibeltal F Alem, and Dinh Thai Hoang.
        % <-this % stops a space
        
\thanks{T.~V.~Khoa, M. Abu Alsheikh and Y. F. Alem are with the University of Canberra, Australia (e-mail: \{khoa.tran, mohammad.abualsheikh, yibe.alem\}@canberra.edu.au).} 

\thanks{D.~H.~Son is with the School of Electrical Engineering, Computing and Mathematical Sciences, Curtin University, Australia and the VNU Information Technology Institute, Hanoi, Vietnam (e-mail: dohaison1998@vnu.edu.vn).}

\thanks{D.~T.~Hoang is with the School of Electrical and Data Engineering, University of Technology Sydney, Australia (e-mail: hoang.dinh@uts.edu.au).}

%\thanks{T.~M.~Hoang is with the Posts and Telecommunications Institute of Technology, Hanoi, (e-mail: hoangtrongminh@ptit.edu.vn).}
}
\maketitle

%\noindent\textit{\textbf{Note:} This work has been submitted to the IEEE for possible publication. Copyright may be transferred without notice, after which this version may no longer be accessible.} \\

\begin{abstract}
This paper proposes a privacy-preserving personalized federated learning framework for cyberattack detection in blockchain networks. The proposed framework addresses the challenges of heterogeneous data distributions across mining nodes and protecting sensitive information during collaborative learning.
%Cyberattack detection plays an important role in protecting blockchain networks. However, detecting cyberattacks accurately remains challenging because mining nodes may have different data distributions and need to protect sensitive information during collaborative learning. To address these challenges, we propose a privacy-preserving personalized federated learning framework for cyberattack detection in blockchain networks. 
Our framework uses Fisher information to measure the importance of model parameters at each mining node. Based on this information, each node combines local and global model parameters to preserve important local knowledge while benefiting from knowledge shared by other nodes. To protect sensitive information, we apply differential privacy by adding Gaussian noise to shared model updates. By retaining parameters with high Fisher information locally and incorporating differentially private global knowledge through parameters with low Fisher information, our framework limits the influence of differential privacy noise on important local parameters, helping preserve detection accuracy.
We evaluate the proposed framework using two blockchain datasets under different numbers of mining nodes, data distributions, and privacy budgets. 
The experimental results demonstrate that our framework achieves average detection accuracies of up to 91.7\% and 92.3\% on the BNaT and BTAT datasets, respectively, at a privacy budget of $\epsilon=5$, while generally outperforming the baseline methods. 
%The experimental results demonstrate that our framework maintains high detection accuracy across different data distributions and privacy settings.
%The results also show that our framework maintains high detection accuracy under different experimental settings, demonstrating its ability to handle different attack patterns while protecting sensitive information.
\end{abstract}


\section{Introduction}\label{sec:introduction}

Blockchain technology has become widely used for secure data sharing in distributed systems. It allows data to be stored and shared among multiple nodes without relying on a central authority. In a blockchain network, transactions are verified by mining nodes and recorded in a shared ledger through a consensus process~\cite{xiao2020survey}. This decentralized process improves transparency and avoids a single point of control. Moreover, once transactions are verified and added to the blockchain, they are difficult to modify, which helps maintain data integrity and trust among the nodes. With these advantages, blockchain has been applied in many areas, including healthcare, finance, the Internet of Things (IoT), supply chains, smart cities, and wireless communications~\cite{arbabi2022survey, rafique2025trustworthy, wu2025blockchain, wang2025blockchain}.

Despite these advantages, blockchain systems remain vulnerable to various cyberattacks targeting their networks, transactions, and smart contracts~\cite{saad2020exploring, leng2020blockchain}. These attacks include denial-of-service (DoS), flooding-of-transactions (FoT), man-in-the-middle (MitM), and smart contract attacks, such as reentrancy and delegatecall-related exploits. Recent incidents have demonstrated the serious consequences of these threats. For example, in April 2026, attackers used a DoS attack against an RPC provider as part of an attack on the KelpDAO cross-chain bridge, resulting in losses of approximately USD 292 million~\cite{LayerZero_Labs}. In May 2026, a delegatecall-related exploit targeting Renegade Dark Pool resulted in the theft of digital assets worth approximately USD 209,000~\cite{DarkNavySecurity}. Furthermore, in July 2026, a flooding attack on the XRP Ledger peer-to-peer network caused widespread node disconnections~\cite{XRP_Ledger}. 
These incidents highlight the need for effective cyberattack detection systems to identify malicious activities and improve the security and reliability of blockchain systems. 
As blockchain technology is increasingly developed and deployed in critical sectors, such as healthcare~\cite{kang2023blockchain} and supply chains~\cite{sharma2022blockchain}, cyberattacks may not only cause financial losses but also directly affect people's health, safety, and daily lives. 
Therefore, developing effective cyberattack detection systems is essential to improving the security and reliability of blockchain systems.

To meet this need, machine learning-based cyberattack detection systems can be deployed at mining nodes to identify malicious activities in blockchain networks. However, some mining nodes may have limited local training data, particularly samples associated with infrequent or previously unobserved cyberattacks. Consequently, models trained independently at these nodes may struggle to learn diverse attack patterns and achieve reliable detection performance. Federated learning (FL)~\cite{mcmahan2017communication} is a collaborative learning approach that allows mining nodes to benefit from knowledge learned across different network environments without directly sharing their raw data. FL has been explored as an effective approach for cyberattack detection in blockchain networks, allowing mining nodes to collaboratively train detection models without sharing their local datasets~\cite{khoa2024collaborative, khoa2025collaborative, khoa2025balancing}. However, FL still faces several challenges when applied to blockchain systems. First, mining nodes may collect different types and amounts of network traffic and attack data, resulting in non-independent and identically distributed (non-IID) data. Such differences can reduce the detection accuracy of conventional FL models~\cite{mora2024enhancing}. Second, although raw data remain local, shared model updates may reveal sensitive information through inference attacks~\cite{mu2022deep, barnawi2024differentially, tchaye2023privacy}. To address this privacy risk, encryption-based %, such as homomorphic encryption (HE) and secure multi-party computation (SMPC), 
and differential privacy (DP) have been investigated. While encryption-based methods can provide strong privacy protection, they often require additional computation and communication resources~\cite{catalfamo2025privacy}. In contrast, DP is generally more lightweight but introduces noise into model updates, which may reduce detection accuracy~\cite{khoa2025balancing, catalfamo2025privacy}. These challenges highlight the need for a learning approach that can handle heterogeneous data while maintaining both data privacy and high detection accuracy in blockchain networks.

Addressing data heterogeneity and privacy leakage together remains a major challenge for FL-based cyberattack detection in blockchain networks. Personalized federated learning (PFL) can improve detection accuracy under non-IID data conditions by adapting models to the local data of each mining node~\cite{fallah2020personalized, tan2022towards}. However, effective personalization requires a balance between local and global knowledge. Relying too much on global knowledge may reduce the ability of local models to detect attacks specific to their environments. In contrast, relying too much on local knowledge may limit the benefits of collaborative learning. This issue becomes particularly important for mining nodes with limited local training data, as their models may not learn sufficient information to recognize diverse cyberattack patterns. Therefore, these nodes need to benefit from collaboratively learned knowledge while preserving the information that remains important to their local environments. Privacy protection makes this balance more difficult. Although DP can protect shared model information~\cite{khoa2025balancing}, the added noise may reduce the quality of global knowledge. When noisy global parameters are used to update important local parameters, they may affect the knowledge learned from local data and reduce detection accuracy. This can weaken the combination of local and global knowledge, making it more difficult to handle non-IID data and accurately detect cyberattacks. Therefore, an effective approach must balance local and global knowledge while protecting sensitive information shared among mining nodes.

To address these challenges, we propose a privacy-preserving personalized federated learning framework for cyberattack detection in blockchain networks. In the proposed framework, each mining node uses Fisher information to measure the importance of model parameters based on its local data. Parameters with high Fisher information are kept locally to preserve important knowledge, while parameters with low Fisher information are updated using the global model to benefit from collaborative learning. To protect data privacy, we add Gaussian noise to shared model updates before aggregation. Although this noise affects the global model, keeping important parameters locally helps reduce its impact on personalized learning, as only less important parameters are updated using the noisy global knowledge. In this way, the proposed framework aims to maintain detection accuracy while protecting sensitive information shared among mining nodes. This enables mining nodes to adapt to different attack patterns and improve cyberattack detection under non-IID data conditions while protecting sensitive local information. The main contributions of this paper are summarized as follows:

\begin{itemize}
	\item We propose a PFL framework for cyberattack detection in blockchain networks. The framework enables mining nodes to collaboratively train detection models while addressing data heterogeneity and protecting sensitive local information.
	
	\item We develop a personalized learning mechanism based on Fisher information to address non-IID data among mining nodes. The mechanism identifies important local model parameters and selectively combines local and global knowledge. This allows each mining node to preserve knowledge specific to its local data while benefiting from collaborative learning.
	
	\item We integrate DP into PFL to protect sensitive information shared among mining nodes. Gaussian noise is added to shared model updates before aggregation. By using Fisher information to retain important local parameters and update less important parameters with the global model, the proposed framework helps reduce the impact of DP noise on personalized learning while supporting collaboration under different privacy requirements.
	
	\item We evaluate the proposed framework using two blockchain cyberattack datasets, BNaT~\cite{khoa2024collaborative} and BTAT~\cite{khoa2025collaborative}. We investigate its detection performance under different levels of data heterogeneity, numbers of mining nodes, and privacy budgets. We also compare the proposed approach with existing FL methods to assess its effectiveness under non-IID data and privacy~constraints.
\end{itemize}

The rest of this paper is organized as follows. Section~\ref{sec:related_works} reviews related work. Section~\ref{sec:system_model} presents the system model. Section~\ref{sec:proposed_system} describes the proposed framework. Section~\ref{sec:setup} introduces the experimental setup. Section~\ref{sec:results} presents and discusses the experimental results. Finally, Section~\ref{sec:conclusion} concludes the paper.
\section{Related works}\label{sec:related_works}

\subsection{Cyberattack Detection in Blockchain Systems}
Several machine learning (ML) and deep learning (DL) approaches have been developed to detect cyberattacks in blockchain networks. In~\cite{feng2024interpretable}, the authors proposed an approach to detect vulnerabilities in Ethereum smart contracts, achieving detection accuracy above 93\%. In~\cite{jiang2024credible}, a blockchain-based ML method was developed to detect link flooding attacks, achieving a detection rate of nearly 100\%. However, these approaches mainly relied on centralized learning, which may be impractical for distributed blockchain networks.
%Although these approaches achieved high detection performance, they mainly relied on centralized learning. Since blockchain networks are inherently decentralized, collecting data from distributed nodes at a central location for model training may not be practical. 
To address this limitation, the authors in~\cite{khoa2024collaborative} proposed a collaborative learning method to detect network-level cyberattacks using blockchain network traffic, achieving 98.6\% detection accuracy. In~\cite{khoa2025collaborative}, the authors developed another collaborative learning method to detect attacks targeting blockchain transactions and smart contracts, achieving 94\% detection accuracy. However, these methods did not fully address the challenges of different data distributions and privacy risks from shared model updates.

\subsection{Personalized Federated Learning for Heterogeneous Data}
Data heterogeneity is a major challenge in FL because participating nodes may have different data distributions. %Conventional FL methods, such as FedAvg~\cite{mcmahan2017communication}, aim to train a common global model, which may not perform equally well across all nodes. 
To address this problem, several PFL approaches have been developed to adapt learning models to local data distributions.
In~\cite{arivazhagan2019federated}, the authors proposed FedPer, which divides neural networks into shared base layers and personalized layers. The shared layers are collaboratively trained across clients, while the personalized layers remain local to adapt the model to each client's data. 
%An independent experimental evaluation reported an accuracy of approximate 85\% on CIFAR-10. 
In~\cite{t2020personalized}, the authors developed pFedMe, which uses Moreau envelopes to optimize personalized models while maintaining collaboration through a global model. Experimental results on MNIST showed that the personalized DNN achieved an accuracy of 99.46\%. %, compared with 98.79\% obtained by FedAvg. 
In~\cite{yang2024fedas}, the authors proposed FedAS to improve consistency between shared and personalized model components through parameter alignment. It also uses the trace of the Fisher Information Matrix (FIM) to determine aggregation weights and reduce the influence of under-trained clients. %Under a Dirichlet parameter of 0.1 and full client participation, 
FedAS achieved accuracies of 91.03\% and 56.37\% on CIFAR-10 and CIFAR-100, respectively, outperforming several existing PFL methods. %Although these methods improve learning under heterogeneous data distributions, they do not directly address privacy protection. When differential privacy is applied to shared model updates, the added noise may affect global knowledge and make it more difficult to balance local and global learning.
Although these methods improve learning with different data distributions, combining local and global knowledge remains challenging when DP noise affects shared model updates. Therefore, PFL methods need to preserve important local parameters while benefiting from privacy-protected global knowledge.

%These studies demonstrate the benefits of personalized learning for heterogeneous data. However, combining local and global knowledge remains challenging when privacy noise affects shared model updates. This motivates the development of personalized learning methods that can preserve important local information while benefiting from privacy-protected global knowledge.

\subsection{Privacy-Preserving Federated Learning}
Although FL allows nodes to train models without sharing raw data, shared model updates may still reveal sensitive information. DP has been used to protect shared model information. In~\cite{khoa2025balancing}, the authors studied several DP methods, including Gaussian and Laplace noise, for cyberattack detection in blockchain networks. The authors examined how DP affects detection accuracy and computational cost. However, their approach mainly focused on the trade-off between privacy and accuracy without directly addressing different data distributions among mining nodes. %Therefore, maintaining high detection accuracy under both DP and non-IID data remains a challenge.

Several studies have improved FL performance under DP and non-IID data conditions. %In~\cite{noble2022differentially}, the authors proposed DP-SCAFFOLD, which combines DP with SCAFFOLD~\cite{karimireddy2020scaffold}. The method uses control variates to reduce differences between local and global model updates caused by non-IID data. It also protects shared information using DP. Experiments on synthetic data showed that DP-SCAFFOLD achieved an accuracy of 45.53\% with a privacy budget of $\epsilon = 3$. 
In~\cite{shi2023make}, the authors proposed DP-FedSAM, which uses sharpness-aware minimization to reduce the negative effects of gradient clipping and DP noise. %The method aims to find flatter loss regions to improve model performance. 
Experimental results showed that DP-FedSAM achieved accuracies of %85.90\% on EMNIST with IID data and 
53.92\% on CIFAR-10 with non-IID data. %a Dirichlet parameter of $0.3$. 
In~\cite{liu2025dp}, the authors proposed DP-FedPGN, which adds a gradient norm penalty during local training to improve model performance under DP. %This helps the global model reach flatter loss regions and reduces the impact of DP noise. 
Using ResNet-10 with non-IID data, the method achieved accuracies of 58.46\% on CIFAR-10 and 23.78\% on CIFAR-100. Both~\cite{shi2023make} and~\cite{liu2025dp} aim to improve model accuracy by encouraging flatter loss regions.
Although these methods reduce the impact of DP noise, they mainly focus on improving the global model. Under non-IID data conditions, personalized models are needed to better adapt to different local data distributions.
%Although these methods aim to reduce the impact of DP noise, they mainly focus on improving the global model. Under non-IID data conditions, a global model may not perform equally well across all nodes because each node has different local data. Therefore, combining local and global knowledge is important to maintain model accuracy while protecting shared information.

Other studies have combined DP with PFL. In~\cite{bietti2022personalization}, the authors proposed Personalized-Private Stochastic Gradient Descent (PPSGD), which learns both local and global model parameters under DP. The method adjusts how much local and global knowledge contributes to the final model. This helps improve the balance between privacy protection and model accuracy. Experiments on synthetic data, StackOverflow, and federated EMNIST showed that personalization can improve model performance under privacy constraints. In~\cite{yang2023dynamic}, the authors proposed FedDPA, which combines Dynamic Fisher Personalization with Adaptive Constraint to improve PFL under DP. The method uses Fisher information to identify important local model parameters and preserve them during personalization. It also applies different constraints to local and shared parameters to reduce the negative effects of gradient clipping. Experimental results showed that FedDPA achieved accuracies of 77.27\% on FEMNIST and 62.63\% on SVHN with a privacy budget of $\epsilon = 4$.

These studies show that DP and PFL can help protect shared information and improve learning under heterogeneous data distributions. However, maintaining accurate cyberattack detection under both heterogeneous data and privacy constraints remains challenging in blockchain systems. %Mining nodes need to benefit from global knowledge while preserving important information learned from their local data. However, 
DP noise may reduce the quality of global knowledge, potentially affecting important local parameters and detection accuracy during personalization. This highlights the need to distinguish between locally important parameters and those that can benefit from global knowledge. Motivated by this challenge, we investigate Fisher information-based personalization with DP-protected model updates for collaborative cyberattack detection in blockchain systems.
%These studies show that DP can protect shared information, while personalization can help models learn from different local data distributions. However, DP noise can reduce the quality of global knowledge shared among nodes. This makes it harder to combine local and global knowledge, especially when mining nodes have different attack patterns. Therefore, an effective approach is needed to protect shared information while maintaining accurate cyberattack detection under non-IID data conditions in blockchain networks.
% \begin{figure*}[t!]
% 	\centering
% 	\includegraphics[width=0.73\linewidth]{figures/System_model.pdf}
% 	\caption{The proposed system model.}
% 	\label{fig:System}
% \end{figure*}
\begin{figure}[t!]
	\centering
	\includegraphics[width=\linewidth]{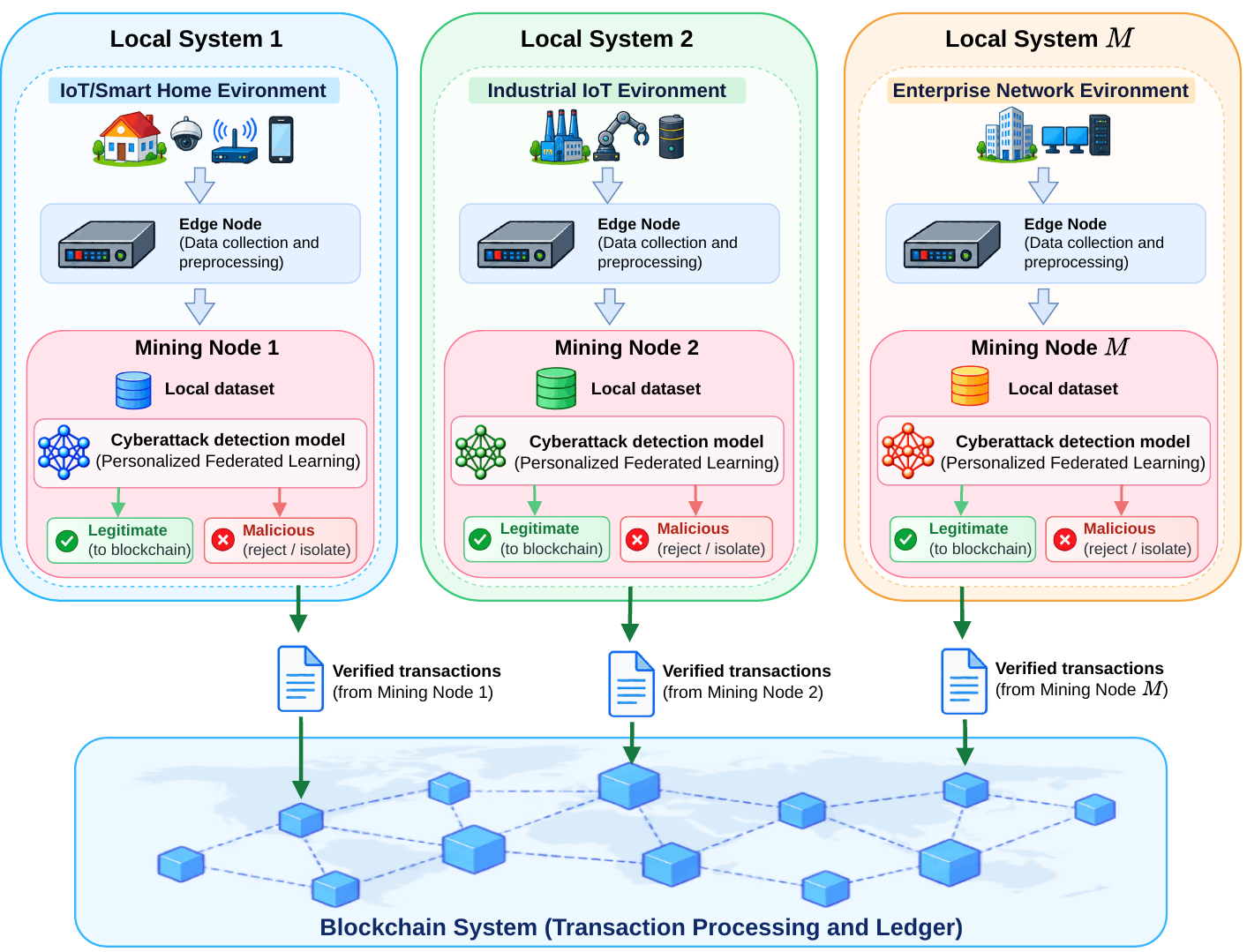}
	\caption{The proposed system model.}
	\label{fig:System}
\end{figure}

%\subsection{Summary and Research Gap}
%Existing studies have made important progress in collaborative cyberattack detection, personalized learning, and privacy protection. However, cyberattack detection in blockchain networks remains challenging because mining nodes often have limited local training data and different data distributions. Each node needs to learn from other nodes to improve detection accuracy while preserving knowledge of its own attack patterns. This requires a balance between local and global knowledge. However, protecting shared model updates with DP introduces noise that may reduce the quality of global knowledge. When noisy global parameters are used to update important local parameters, they may affect local knowledge and reduce detection accuracy. To address these challenges, we use Fisher information to identify and retain important local parameters, while less important parameters are updated using DP-protected global knowledge. This allows mining nodes to benefit from collaborative learning while reducing the impact of DP noise on important local knowledge and protecting sensitive information.

\section{System model}\label{sec:system_model}
\begin{figure*}[t!]
	\centering
	\includegraphics[width=0.73\linewidth]{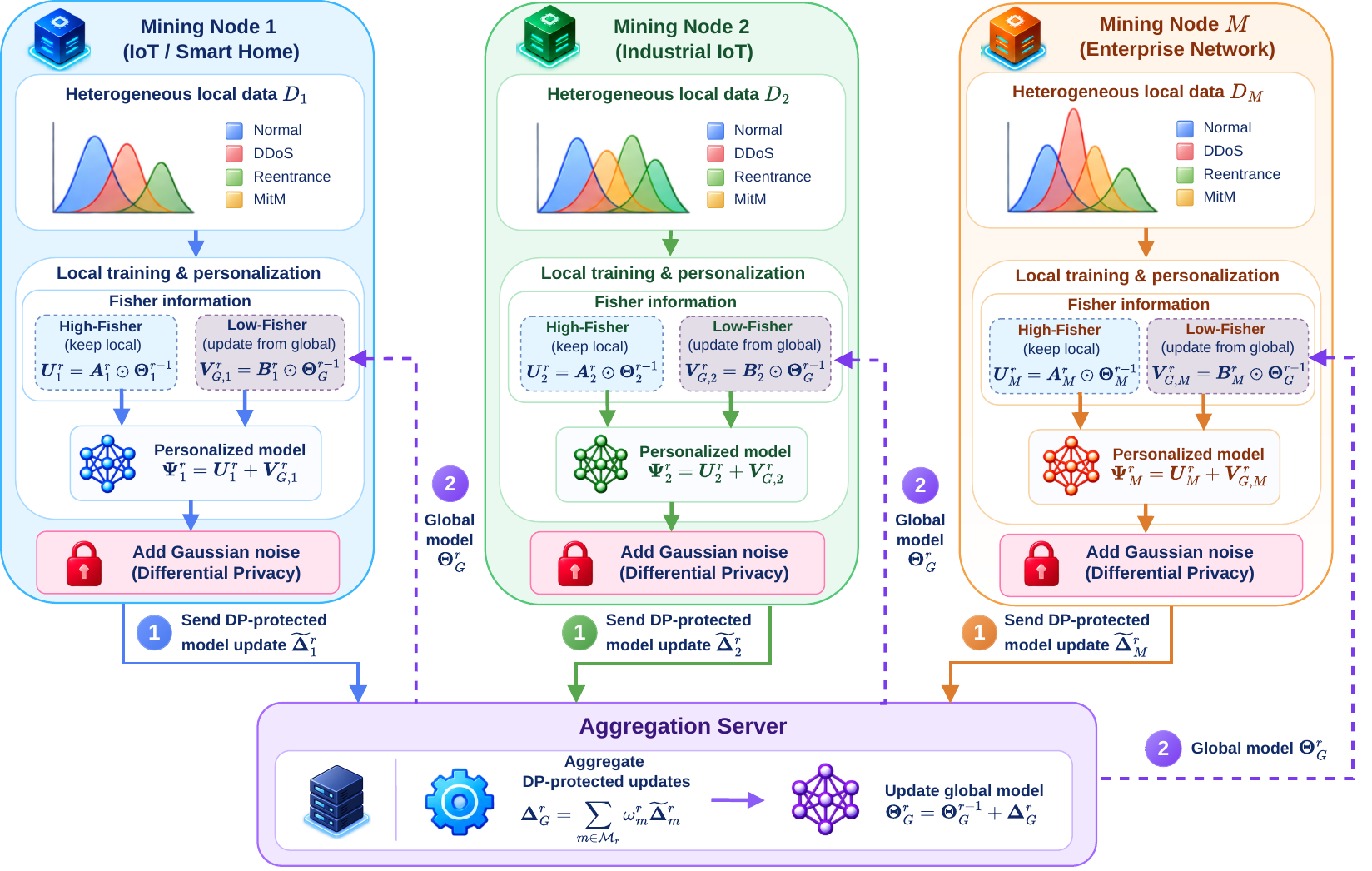}
	\caption{The PFL for cyberattack detection in blockchain systems.}
	\label{fig:PFL}
\end{figure*}

Fig.~\ref{fig:System} shows the system model of the proposed framework. The system consists of several local networks connected to a blockchain network. Each local network includes an edge node and a mining node. The edge nodes collect data from local devices, such as IoT devices, industrial systems, and smart home devices. They then convert the collected information into transactions and send them to the mining node. Each mining node is equipped with a DL model to detect cyberattacks in its local network. This model helps the mining node identify normal and malicious activities before processing transactions in the blockchain network.

Mining nodes may have different amounts of local training data. In particular, some mining nodes may collect insufficient samples of certain cyberattack types, making it difficult to train accurate detection models independently. In addition, the amount and types of data may differ across mining nodes. For example, some mining nodes may receive more attack traffic than others, while some attack types may only appear in certain local networks. As a result, the local datasets are often non-IID. These limitations make it difficult for each mining node to train an accurate cyberattack detection model using only its own data.

To address this problem, the mining nodes work together to learn from each other without sharing their raw data. Each mining node trains its model using local data and shares model updates with an aggregation server, as illustrated in Fig.~\ref{fig:PFL}. In practice, the aggregation server can be deployed as a separate server within a private network or hosted directly on one of the mining nodes~\cite{khoa2024collaborative}. The mining nodes and the aggregation server can communicate through a private network, separate from the blockchain network. This network is used to exchange model updates and global models without storing them on the blockchain.
The server combines these updates to build a global model and sends it back to the mining nodes. In this way, each mining node can gain knowledge from other networks and improve its detection accuracy. However, since the local data are different, each mining node also needs to keep the knowledge learned from its own network. Therefore, the proposed framework combines local and global knowledge to build a personalized cyberattack detection model for each mining node.

Although raw data are kept within each local network, sharing model updates may still reveal sensitive information about the local training data~\cite{mu2022deep, barnawi2024differentially, tchaye2023privacy}. This creates a privacy risk during the collaborative learning process. To reduce this risk, the proposed framework uses DP to protect the shared model updates. Before sending an update, each mining node adds Gaussian noise to the model update to protect sensitive information. This helps reduce the risk of privacy leakage during collaborative learning. By combining PFL with DP, the proposed framework aims to improve cyberattack detection accuracy across different local networks while protecting their training information. The detailed framework is presented in Section~\ref{sec:proposed_system}.

\section{Privacy-Preserving Personalized Cyberattack Detection Framework}\label{sec:proposed_system}

Fig.~\ref{fig:PFL} illustrates the proposed privacy-preserving personalized federated learning framework for cyberattack detection in blockchain systems. In each epoch, each mining node uses Fisher information to identify important parameters in its local model. The high-Fisher parameters are kept from the previous local model, while the low-Fisher parameters are obtained from the received global model to construct a personalized model. 
After local training, the complete model update is protected with Gaussian noise before being sent to the aggregation server through a private network. The server aggregates the DP-protected updates and distributes the updated global model to the mining nodes for the next epoch. By preserving important local parameters, the proposed framework aims to reduce the impact of DP noise on local knowledge while benefiting from collaborative learning. The details of each step are presented in the following subsections.

%The personalized model is then trained using local network data. After training, the Gaussian noise is added to protect data privacy before transmitting the complete local model update to the aggregation server through a private network, separate from the blockchain network. The server aggregates the received DP-protected updates to update the global model, which is then distributed to the mining nodes for the next epoch. By retaining locally important parameters and incorporating global knowledge through less important parameters, the proposed framework aims to reduce the impact of DP noise on personalized learning while benefiting from collaborative cyberattack detection. The details of each step are presented in the following subsections.

\subsection{Local Learning Models at Mining Nodes}

We denote $\mathcal{M}=\{1,2,\ldots,M\}$ as a set of $M$ mining nodes which participate in the collaborative learning process, where $m\in\mathcal{M}$ represents a mining node. Each mining node $m$ receives network traffic collected from its associated local system and stores this information locally for training its local learning model. The dataset available at mining node $m$ is defined as $\boldsymbol{\mathcal{D}}_m = \left\{(\boldsymbol{x}_{m,i},y_{m,i}) \right\}_{i=1}^{N_m} $ where $N_m$ denotes the number of local samples, $\boldsymbol{x}_{m,i}$ is the input feature vector of sample $i$, and $y_{m,i}$ is its corresponding network behavior label indicating normal traffic or a type of cyberattack. 
Before model training, the input features are preprocessed as $\widetilde{\boldsymbol{x}}_{m,i} = \mathcal{P}\left(\boldsymbol{x}_{m,i}\right) $ where $\mathcal{P}(\cdot)$ represents the preprocessing process. The preprocessed local dataset is therefore expressed as $\widetilde{\boldsymbol{\mathcal{D}}}_m = \left\{ (\widetilde{\boldsymbol{x}}_{m,i},y_{m,i}) \right\}_{i=1}^{N_m}$. 

Let $\boldsymbol{\Theta}_m^r$ denote the parameters of the local learning model at mining node $m$ in global epoch $r$. Given an input sample, the model produces predicted class probabilities as follows:
\begin{equation}
\begin{aligned}
	\label{eqn1}
	\boldsymbol{\widehat{\mathbf{y}}}_{m,i}^{\,r} = f\left( \widetilde{\boldsymbol{x}}_{m,i}; \boldsymbol{\Theta}_m^r \right),
\end{aligned}
\end{equation}
where $f(\cdot)$ represents the local learning model. Given $C$ as the number of network behavior classes and a mini-batch $\mathcal{B}_m$ containing $B$ samples, %the classification loss is calculated using cross-entropy as 
the local learning model is trained using the cross-entropy loss as follows:
\begin{equation}
\begin{aligned}
	\label{eqn2}
	\mathcal{J}_m^{\mathrm{CE}}	= -\frac{1}{B} \sum_{i\in\mathcal{B}_m} \sum_{c=1}^{C} y_{m,i,c} \log \left( \widehat{y}_{m,i,c} \right).
\end{aligned}
\end{equation}

Since the mining nodes may serve different IoT, industrial, or other network environments, the occurrence and characteristics of cyberattacks can differ considerably among their local datasets. Therefore, the local network data are generally non-IID, and the joint data distributions at different mining nodes can be expressed as $P_m(\boldsymbol{x},y) \neq P_n(\boldsymbol{x},y)$ with $ m\neq n$. %In particular, the proportions of normal traffic and different attack classes may vary considerably among the mining nodes. 
Therefore, directly replacing local models with a common global model may reduce their ability to detect attacks specific to each network. To address this issue, we use Fisher information to identify important local parameters and preserve them during personalization, while the remaining parameters are obtained from the global model.

%Due to this heterogeneous data distribution, directly replacing this locally learned knowledge with a common global model may reduce its ability to detect attacks specific to the local environment. To address this problem, we propose to use Fisher information to identify important local model parameters and preserve them during personalization. The remaining parameters are obtained from the received global model, allowing each mining node to benefit from collaborative learning while retaining important local knowledge.

\subsection{Fisher Information-Based Personalized Model Construction}

%Different mining nodes may observe different attack patterns due to variations in connected devices, network configurations, services, and local activities. Consequently, model parameters that are important for identifying cyberattacks in one local network may not have the same importance in another network. To preserve such locally important detection knowledge, Fisher information is used to estimate the importance of individual model parameters
Since mining nodes may have different local data distributions, the importance of model parameters can vary across nodes. We use Fisher information to estimate the importance of individual parameters based on local training data~\cite{yang2023dynamic}. At the beginning of epoch $r$, mining node $m$ keeps its locally trained model $\boldsymbol{\Theta}_m^{r-1}$ from the previous round and receives the latest global model $\boldsymbol{\Theta}_G^{r-1}$. %Instead of directly replacing the local model with the global model, the mining node identifies locally important parameters using Fisher information. Specifically, 
We estimate Fisher information using the squared gradients of the log predicted probability over local training samples. For parameter $j$ in layer $k$, the estimated Fisher information is calculated as follows~\cite{yang2023dynamic}:
\begin{equation}
	\begin{aligned}
		\label{eqn3}
		\widehat{F}_{m,k,j}^{r} = \frac{1}{N_m}	\sum_{i=1}^{N_m} \left(	\frac{\partial \log p(y_{m,i}\mid \widetilde{\boldsymbol{x}}_{m,i}; \boldsymbol{\Theta}_m^{r-1})} {\partial \theta_{m,k,j}^{r-1}} \right)^2.
	\end{aligned}
\end{equation}

The estimated Fisher information is then normalized within each layer using min-max normalization, where $h$ is a dummy index running over all parameters in layer $k$. For simplicity, the normalized values are referred to as Fisher information throughout the remainder of this paper. The normalization is defined as follows:
\begin{equation}
	\begin{aligned}
		\label{eqn3_norm}
		\mathcal{F}_{m,k,j}^{r} =	\frac{ \widehat{F}_{m,k,j}^{r} - \min_h \widehat{F}_{m,k,h}^{r}	}{ \max_h \widehat{F}_{m,k,h}^{r} - \min_h \widehat{F}_{m,k,h}^{r} }.
	\end{aligned}
\end{equation}

A higher Fisher value indicates that a parameter is more important for the local training data. Accordingly, a predefined threshold $\tau$ is used to separate high-Fisher and low-Fisher parameters. The binary Fisher mask is defined as follows~\cite{yang2023dynamic}:
\begin{equation}
	\begin{aligned}
		\label{eqn4}
		A_{m,k,j}^{r} =	
		\begin{cases}
			1, & \mathcal{F}_{m,k,j}^{r}>\tau,\\
			0, & \mathcal{F}_{m,k,j}^{r}\leq\tau,
		\end{cases}
	\end{aligned}
\end{equation}
where $A_{m,k,j}^r=1$ denotes a locally important parameter (high-Fisher parameter). The complete Fisher mask $\boldsymbol{A}_m^r$ is formed by collecting the binary masks of all model parameters. The personalized parameters, which are kept from the previous local model, are calculated as follows:
\begin{equation}
	\begin{aligned}
		\label{eqn5}
		\boldsymbol{U}_{m}^{r} = \boldsymbol{A}_{m}^{r}	\odot \boldsymbol{\Theta}_{m}^{r-1},
	\end{aligned}
\end{equation}
where $\odot$ denotes element-wise multiplication. To identify the low-Fisher parameters obtained from the global model, we define a complementary mask $B_{m,k,j}^{r} = 1-A_{m,k,j}^{r}$. The complete complementary mask $\boldsymbol{B}_m^r$ is formed in the same way. The parameters obtained from the global model are given~by:
\begin{equation}
	\begin{aligned}
		\label{eqn6}
		\boldsymbol{V}_{G,m}^{r} = \boldsymbol{B}_{m}^{r} \odot \boldsymbol{\Theta}_{G}^{r-1}.
	\end{aligned}
\end{equation}

The personalized model for mining node $m$ is then constructed by combining the high-Fisher parameters retained from the local model with the low-Fisher parameters obtained from the global model as follows:
\begin{equation}
	\begin{aligned}
		\label{eqn7}
		\boldsymbol{\Psi}_{m}^{r} =	\boldsymbol{U}_{m}^{r} + \boldsymbol{V}_{G,m}^{r} = \boldsymbol{A}_{m}^{r} \odot \boldsymbol{\Theta}_{m}^{r-1} +	\boldsymbol{B}_{m}^{r} \odot \boldsymbol{\Theta}_{G}^{r-1}.
	\end{aligned}
\end{equation}
% \begin{equation}
% 	\begin{aligned}
% 		\label{eqn7}
% 		\boldsymbol{\Psi}_{m}^{r} = \boldsymbol{A}_{m}^{r} \odot \boldsymbol{\Theta}_{m}^{r-1} +	\boldsymbol{B}_{m}^{r} \odot \boldsymbol{\Theta}_{G}^{r-1}.
% 	\end{aligned}
% \end{equation}

%Thus, parameters with Fisher information above $\tau$ are preserved from the previous local model, whereas the remaining parameters are replaced by their corresponding global parameters.
Therefore, high-Fisher parameters are retained from the previous local model to preserve important local detection knowledge, while low-Fisher parameters are obtained from the global model to incorporate knowledge learned from other mining nodes. By combining these two parameter groups, each mining node constructs a personalized model that balances local and global knowledge.

%Therefore, high-Fisher parameters are retained from the previous local model to preserve knowledge important for detecting cyberattacks in the local network. In contrast, low-Fisher parameters are replaced by the corresponding parameters from the received global model, allowing the mining node to benefit from knowledge learned collaboratively across other network environments. By combining these two parameter groups, each mining node constructs a personalized model that balances local and global knowledge.

\subsection{Adaptive Constraint-Based Local Learning}

After constructing the personalized model in Eq.~\eqref{eqn7}, mining node $m$ locally trains its model using $\widetilde{\boldsymbol{\mathcal{D}}}_m$. %The local optimization aims to improve cyberattack classification while updating the high-Fisher and low-Fisher parameter groups separately.
The local training is performed using two optimization stages. Both stages use the global model $\boldsymbol{\Theta}_G^{r-1}$ as the reference, while the Fisher masks determine which parameter group is updated. Let $\boldsymbol{\theta}_{m,\ell}^{r,e}$ denote the $\ell$-th parameter tensor of the local model during local epoch $e$, and let $\boldsymbol{\theta}_{G,\ell}^{r-1}$ denote the corresponding parameter tensor of the global model. Their difference is $\boldsymbol{d}_{m,\ell}^{r,e} = \boldsymbol{\theta}_{m,\ell}^{r,e} - \boldsymbol{\theta}_{G,\ell}^{r-1}$. With $L$ denoting the number of parameter tensors and $\lambda_1$ controlling the strength of the constraint on high-Fisher parameters, the first objective function for the personalized parameters is~\cite{li2020federated}:
\begin{equation}
	\begin{aligned}
		\label{eqn8}
		\mathcal{J}_{m,P}^{r,e}	= \mathcal{J}_{m}^{\mathrm{CE}}	+ \frac{\lambda_1}{2} \sum_{\ell=1}^{L}	\left\| \boldsymbol{d}_{m,\ell}^{r,e} \right\|_2.
	\end{aligned}
\end{equation}

%During this optimization stage, gradients are applied to the high-Fisher parameters identified for the local cyberattack detection task. This enables the model to continue learning from local attack and normal traffic samples while controlling excessive deviation from the global model. After backpropagation, the Fisher mask is applied to the gradients so that only the locally important parameters are updated as follows:
In the first optimization stage, the high-Fisher parameters are updated using local training data, while low-Fisher parameters remain unchanged. After backpropagation, the gradients are masked to restrict the updates to the high-Fisher parameter group. Specifically, we define $\boldsymbol{M}_{m,P}^{r} \triangleq \boldsymbol{1}_{\{\boldsymbol{U}_m^r \neq 0\} } $, where $\boldsymbol{1}_{\{\cdot\}}$ denotes the element-wise indicator function. The parameter update is expressed as follows~\cite{kingma2014adam}:
\begin{equation}
	\begin{aligned}
		\label{eqn9}
		\boldsymbol{\Theta}_m \leftarrow \operatorname{Adam}_{P} \left(	\boldsymbol{\Theta}_m, \boldsymbol{M}_{m,P}^{r}	\odot \nabla_{\boldsymbol{\Theta}_m} \mathcal{J}_{m,P}^{r,e} \right),
	\end{aligned}
\end{equation}
where $\nabla_{\boldsymbol{\Theta}_m} \mathcal{J}_{m,P}^{r,e}$ denotes the gradient of the first-stage objective with respect to the model parameters, $\boldsymbol{M}_{m,P}^{r}$ is the binary mask used to select the high-Fisher parameter group, and $\operatorname{Adam}_{P}(\cdot)$ represents one parameter update performed by the Adam optimizer using the supplied masked gradients. This allows the mining node to continue learning from local data while preserving the distinction between high-Fisher and low-Fisher parameters.

The second optimization stage updates the low-Fisher parameters using local training data, while the high-Fisher parameters remain unchanged. Its objective function is defined as follows~\cite{yang2023dynamic}:
\begin{equation}
	\begin{aligned}
		\label{eqn10}
		\mathcal{J}_{m,S}^{r,e}	= \mathcal{J}_{m}^{\mathrm{CE}} + \frac{\lambda_2}{2} \left| \sum_{\ell=1}^{L}	\left\| \boldsymbol{d}_{m,\ell}^{r,e} \right\|_2 -	C_{\mathrm{clip}} \right|,
	\end{aligned}
\end{equation}
where $\lambda_2$ controls the strength of the constraint and $C_{\mathrm{clip}}$ denotes the clipping threshold. This second optimization stage allows the low-Fisher parameters, which were initialized from the global model, to learn from local training data while encouraging the sum of parameter deviations to remain close to the clipping threshold. %Consequently, these parameters can contribute useful detection knowledge to subsequent collaborative aggregation while regulating the magnitude of local model updates. 
During the second optimization stage, gradients are masked to update the low-Fisher parameter group. Specifically, we define $\boldsymbol{M}_{m,S}^{r} \triangleq
\boldsymbol{1}_{\{\boldsymbol{V}_{G,m}^{r} \neq 0\}}$ as the binary mask used to select this parameter group. The corresponding parameter update is expressed as follows:
\begin{equation}
	\begin{aligned}
		\label{eqn11}
		\boldsymbol{\Theta}_m \leftarrow \operatorname{Adam}_{S} \left(	\boldsymbol{\Theta}_m,	\boldsymbol{M}_{m,S}^{r} \odot \nabla_{\boldsymbol{\Theta}_m} \mathcal{J}_{m,S}^{r,e} \right),
	\end{aligned}
\end{equation}
where $\nabla_{\boldsymbol{\Theta}_m} \mathcal{J}_{m,S}^{r,e}$ denotes the gradient of the second-stage objective with respect to the model parameters, and $\operatorname{Adam}_{S}(\cdot)$ represents one parameter update performed by the Adam optimizer in the second optimization stage. Thus, only the low-Fisher parameters selected by $\boldsymbol{M}_{m,S}^{r}$ are updated during this stage. The clipping-aware regularization in Eq.~\eqref{eqn10} encourages the sum of parameter deviations from the global model to remain close to $C_{\mathrm{clip}}$.

After completing the two optimization stages for the predefined number of local epochs, the resulting local model is denoted by $\boldsymbol{\Theta}_m^r$. The complete local model update is then calculated as the difference between the trained local model and the global model received at the beginning of round $r$~\cite{mcmahan2017communication}:
\begin{equation}
	\begin{aligned}
		\label{eqn12}
		\boldsymbol{\Delta}_m^r	= \boldsymbol{\Theta}_m^r -	\boldsymbol{\Theta}_G^{r-1}.
	\end{aligned}
\end{equation}

The update $\boldsymbol{\Delta}_m^r$ represents the changes learned by mining node $m$ from its local network traffic relative to the previous global cyberattack detection model. %Since the high-Fisher and low-Fisher parameter groups are dynamically determined in each epoch, the complete local model update, including both parameter groups, is used for collaborative aggregation. 
Before transmission, this update is protected using clipping and DP, as described in the following subsection.

%The personalized and shared components of the model are dynamically determined according to the Fisher information at each epoch. The personalized parameters preserve the knowledge specific to the local network, whereas the shared parameters facilitate collaborative learning across mining nodes. Since the parameter partition may change dynamically between epochs, the complete model update $\boldsymbol{\Delta}_m^r$ is processed for collaborative updating. Before transmission, this update is further protected by the clipping and differential privacy mechanisms described in the following subsection.

\subsection{Differentially Private Collaborative Cyberattack Detection}

Although raw network traffic remains at each mining node, shared model updates learned from local cyberattack data may still reveal information about the underlying training data. Therefore, the complete local update, including both high-Fisher and low-Fisher parameters, in  Eq.~\eqref{eqn12} is clipped and perturbed with Gaussian noise before transmission.
The $L_2$-norm of the complete model update is first calculated across all parameter tensors as $\left\| \boldsymbol{\Delta}_m^r \right\|_2 = \sqrt{ \sum_{\ell=1}^{L} \left\| \boldsymbol{\Delta}_{m,\ell}^r \right\|_2^2}$. The complete update is then clipped as follows~\cite{geyer2017differentially}:
\begin{equation}
	\begin{aligned}
		\label{eqn13}
		\overline{\boldsymbol{\Delta}}_m^r = \frac{	\boldsymbol{\Delta}_m^r	}{ \max	\left( 1, \frac{ \left\|\boldsymbol{\Delta}_m^r\right\|_2 }{	C_{\mathrm{clip}} } \right)	}.
	\end{aligned}
\end{equation}

When $\|\boldsymbol{\Delta}_m^r\|_2 \leq C_{\mathrm{clip}}$, the update remains unchanged. Otherwise, it is proportionally scaled to ensure that $\|\overline{\boldsymbol{\Delta}}_m^r\|_2 \leq C_{\mathrm{clip}}$. This clipping operation bounds the magnitude of each local update and limits its contribution to the global model before Gaussian noise is added.
%When $\|\boldsymbol{\Delta}_m^r\|_2\leq C_{\mathrm{clip}}$, the update remains unchanged. Otherwise, the complete update is proportionally scaled so that its norm is bounded by $C_{\mathrm{clip}}$. Clipping bounds the magnitude of the update and limits its contribution to the global model.
%As established in Lemma~\ref{lem:bounded_update} in Appendix~\ref{app:properties}, the clipping operation guarantees that $\|\overline{\boldsymbol{\Delta}}_m^r\|_2\leq C_{\mathrm{clip}}$ for every participating mining node.
DP is controlled by the privacy parameters, $\epsilon$ and $\delta$, where $\epsilon$ denotes the privacy budget and $\delta$ represents a small probability of privacy failure. For two adjacent datasets $\mathcal{D}$ and $\mathcal{D}'$, a randomized mechanism $\mathcal{A}$ satisfies $(\epsilon,\delta)$-DP if~\cite{dwork2014algorithmic}:
\begin{equation}
	\begin{aligned}
		\label{eqn14}
		\Pr\!\left[\mathcal{A}(\mathcal{D})\in\mathcal{S}\right]
		\leq e^{\epsilon}
		\Pr\!\left[\mathcal{A}(\mathcal{D}')\in\mathcal{S}\right]+\delta,
	\end{aligned}
\end{equation}
where $\mathcal{S}$ denotes any measurable subset of the output space of the randomized mechanism $\mathcal{A}$. A smaller $\epsilon$ provides stronger privacy but generally requires more noise to be added to the model updates. In the proposed framework, the noise multiplier $\sigma$ is calculated using a R\'enyi differential privacy (RDP) accountant~\cite{wang2019subsampled}:
\begin{equation}
	\begin{aligned}
		\label{eqn15}
		\sigma = \mathcal{R}_{\mathrm{RDP}}\!\left(\epsilon,\delta,q,T\right),
	\end{aligned}
\end{equation}
where $\mathcal R_{\mathrm{RDP}}(\cdot)$ denotes the RDP-based procedure for determining the noise multiplier, $q$ is the sample rate and $T$ is the total number of training steps. Thus, changing the privacy budget $\epsilon$ changes the required noise multiplier $\sigma$. The same $\sigma$ is used by all mining nodes, while each mining node independently generates its own Gaussian noise. The standard deviation of the noise at each mining node is $\sigma_{\mathrm{node}} = C_{\mathrm{clip}}\sigma/\sqrt{M}$. Therefore, with $\boldsymbol{I}$ denoting the identity matrix, the Gaussian noise generated at mining node $m$ is~\cite{dwork2014algorithmic,geyer2017differentially}:
%where $q$ denotes the sample rate and $T$ is the total number of optimization steps considered by the privacy accountant. The resulting $\sigma$ is a common noise multiplier shared by all mining nodes. Each mining node then independently generates Gaussian noise using this common multiplier. The standard deviation of the Gaussian noise added at each mining node is $\sigma_{\mathrm{node}} = \frac{C_{\mathrm{clip}}\sigma}{\sqrt{M}}$. Accordingly, where $\boldsymbol{I}$ denotes the identity matrix with a dimension corresponding to the model update, the Gaussian noise generated at mining node $m$ is:
%For a predefined privacy budget, the noise multiplier $\sigma$ is determined using the privacy accounting procedure. The standard deviation of the Gaussian noise added at each mining node is $\sigma_{\mathrm{node}} = \frac{ C_{\mathrm{clip}}\sigma }{	\sqrt{M}}$. Accordingly, where $\boldsymbol{I}$ denotes the identity matrix with a dimension corresponding to the model update, the Gaussian noise generated at mining node $m$ is:
\begin{equation}
	\begin{aligned}
		\label{eqn16}
		\boldsymbol{z}_m^r \sim \mathcal{N}	\left( \boldsymbol{0}, \frac{ C_{\mathrm{clip}}^2\sigma^2 }{ M}	\boldsymbol{I} \right).
	\end{aligned}
\end{equation}

The DP-protected local model update is therefore obtained as follows:
\begin{equation}
	\begin{aligned}
		\label{eqn17}
		\widetilde{\boldsymbol{\Delta}}_m^r	= \overline{\boldsymbol{\Delta}}_m^r + \boldsymbol{z}_m^r.
	\end{aligned}
\end{equation}

Only the DP-protected model update $\widetilde{\boldsymbol{\Delta}}_m^r$ is transmitted for collaborative aggregation while %is transmitted to the aggregation server through the private network for collaborative aggregation.
the trained local model $\boldsymbol{\Theta}_m^r$ remains at the mining node for personalization in the next epoch. %and is subsequently used to preserve locally important detection knowledge in the next epoch. 
Let $\mathcal M_r\subseteq\mathcal M$ denote the set of mining nodes participating in epoch $r$. Since mining nodes may contain different numbers of training samples, the DP-protected model updates are weighted according to their local dataset sizes. The aggregation weight of mining node $m$ is~\cite{mcmahan2017communication}:
\begin{equation}
	\begin{aligned}
		\label{eqn18}
		\omega_m^r	= \frac{ N_m }{	\displaystyle \sum_{q\in\mathcal{M}_r}N_q }, \qquad	\sum_{m\in\mathcal{M}_r}\omega_m^r=1.
	\end{aligned}
\end{equation}

The protected local updates are then aggregated using the result of  Eq.~\eqref{eqn18} as follows:
\begin{equation}
	\begin{aligned}
		\label{eqn19}
		\boldsymbol{\Delta}_G^r	= \sum_{m\in\mathcal{M}_r} \omega_m^r \widetilde{\boldsymbol{\Delta}}_m^r.
	\end{aligned}
\end{equation}

Since Gaussian noise is independently generated at each mining node, the aggregated noise $\boldsymbol{z}_G^r = \sum_{m\in\mathcal{M}_r}\omega_m^r\boldsymbol{z}_m^r$ also follows a Gaussian distribution. Under the data-size-weighted aggregation in  Eq.~\eqref{eqn19}, its covariance is given by \(\operatorname{Cov}(\boldsymbol z_G^r)=\frac{C_{\mathrm{clip}}^2\sigma^2}{M}\left(\sum_{m\in\mathcal M_r}(\omega_m^r)^2\right)\boldsymbol I\). Thus, the effective noise variance depends on the aggregation weights and the number of participating mining nodes. The global model is then updated by:
%Since Gaussian noise is independently generated at each mining node, the aggregated noise also follows a Gaussian distribution. Its covariance under the data-size-weighted aggregation in~(\ref{eqn19}) is characterized in Proposition~\ref{prop:aggregated_noise} in Appendix~\ref{app:properties}. The global model is then updated as follows:
\begin{equation}
	\begin{aligned}
		\label{eqn20}
		\boldsymbol{\Theta}_G^r = \boldsymbol{\Theta}_G^{r-1} + \boldsymbol{\Delta}_G^r,
	\end{aligned}
\end{equation}

The updated global model $\boldsymbol{\Theta}_G^r$ is then distributed to the mining nodes for the next epoch. Each mining node then recalculates Fisher information using its retained local model and constructs a new personalized model using  Eq.~\eqref{eqn7} with the updated epoch to $r+1$. 
%Specifically, high-Fisher parameters are retained from the local model, while low-Fisher parameters are obtained from the updated global model.
%The resulting personalized model $\boldsymbol{\Psi}_m^{r+1}$ is used to initialize local training in the next epoch.
By repeating this process, the proposed framework aims to reduce the influence of DP noise on important local detection knowledge while maintaining the benefits of collaborative learning. The overall training procedure of the proposed framework is summarized in Algorithm~\ref{alg:proposed}.
%The updated global model $\boldsymbol{\Theta}_G^r$ is then distributed to the mining nodes for the next epoch. Rather than directly replacing the locally trained models, each mining node recalculates Fisher information using its retained local model and constructs a new personalized model: %Importantly, the received global model does not directly replace the locally trained model. At the beginning of the next epoch, Fisher information is recalculated using the retained local model to identify high-Fisher and low-Fisher parameters. A new personalized model is then constructed as:
%\begin{equation}
%	\begin{aligned}
%		\label{eqn21}
%		\boldsymbol{\Psi}_m^{r+1} =	\boldsymbol{A}_m^{r+1} \odot \boldsymbol{\Theta}_m^r +	\boldsymbol{B}_m^{r+1} \odot \boldsymbol{\Theta}_G^r.
%	\end{aligned}
%\end{equation}

%As in equation~(\ref{eqn21}), high-Fisher parameters are retained from the locally trained model, while low-Fisher parameters are replaced by the corresponding parameters from the updated global model. This allows each mining node to preserve important local detection knowledge while incorporating DP-protected global knowledge through less important parameters. The resulting personalized model $\boldsymbol{\Psi}_m^{r+1}$ is then used to initialize local training in the next epoch. By repeating this process, the framework reduces the influence of DP noise on important local parameters while maintaining the benefits of collaborative learning. The overall training procedure of the proposed framework is summarized in Algorithm~\ref{alg:proposed}.
\begin{algorithm}[t]
	\caption{Privacy-Preserving Personalized Cyberattack Detection}
	\label{alg:proposed}
    \small
	\begin{algorithmic}[1]
		
		\REQUIRE $\mathcal{M}=\{1,\ldots,M\}$ with $\{\mathcal{D}_m\}_{m=1}^{M}$; initial global model $\boldsymbol{\Theta}_G^{0}$; number of epochs $R$; number of local epochs $E$; $\tau$; $C_{\mathrm{clip}}$; $\sigma$; $\lambda_1$ and $\lambda_2$.
		
		\ENSURE $\boldsymbol{\Theta}_G^{R}$ and $\{\boldsymbol{\Theta}_m^{R}\}_{m=1}^{M}$.
		
		\STATE Initialize $\boldsymbol{\Theta}_m^{0}
		\leftarrow \boldsymbol{\Theta}_G^{0}$, $\forall m\in\mathcal{M}$.
		
		\FOR{$r=1$ to $R$}
		
		\STATE Select participating mining nodes
		$\mathcal{M}_r\subseteq\mathcal{M}$.
		
		\FORALL{$m\in\mathcal{M}_r$}
		
 		\STATE Compute and normalize $\boldsymbol{\mathcal{F}}_m^r$ using Eqs.~\eqref{eqn3} and~\eqref{eqn3_norm}.
		
		\STATE Construct $\boldsymbol{A}_m^r$ and $\boldsymbol{B}_m^r$	as in Eq.~\eqref{eqn4}.
		
		\STATE Retain $\boldsymbol{U}_m^r$ from $\boldsymbol{\Theta}_m^{r-1}$ using Eq.~\eqref{eqn5}.
		
		\STATE Obtain $\boldsymbol{V}_{G,m}^r$ from $\boldsymbol{\Theta}_G^{r-1}$ using Eq.~\eqref{eqn6}.
		
		\STATE Construct $\boldsymbol{\Psi}_m^r$ as in Eq.~\eqref{eqn7}.
		
		\STATE Set $\boldsymbol{\Theta}_m^r	\leftarrow \boldsymbol{\Psi}_m^r$.
		
		\FOR{$e=1$ to $E$}
		\STATE Stage 1: Train and update the high-Fisher parameters as in Eqs.~\eqref{eqn8} and~\eqref{eqn9}.
		\ENDFOR
		
		\FOR{$e=1$ to $E$}
		\STATE Stage 2: Train and update the low-Fisher parameters as in Eqs.~\eqref{eqn10} and~\eqref{eqn11}.
		\ENDFOR
		
		\STATE Compute $\boldsymbol{\Delta}_m^r$ as in Eq.~\eqref{eqn12}.
		
		\STATE Clip $\boldsymbol{\Delta}_m^r$ to obtain	$\overline{\boldsymbol{\Delta}}_m^r$ as in Eq.~\eqref{eqn13}.
		
		\STATE Generate Gaussian noise $\boldsymbol{z}_m^r$ as in Eq.~\eqref{eqn16}.
		
		\STATE Obtain $\widetilde{\boldsymbol{\Delta}}_m^r$ as in Eq.~\eqref{eqn17}.
		
		\STATE Send $\widetilde{\boldsymbol{\Delta}}_m^r$ for collaborative aggregation.
		
		\ENDFOR
		
		\STATE Calculate aggregation weights $\{\omega_m^r\}_{m\in\mathcal{M}_r}$ as in Eq.~\eqref{eqn18}.
		
		\STATE Aggregate the DP-protected local model updates to obtain	$\boldsymbol{\Delta}_G^r$ as in Eq.~\eqref{eqn19}.
		
		\STATE Update $\boldsymbol{\Theta}_G^r$	as in Eq.~\eqref{eqn20}.
		
		\STATE Distribute $\boldsymbol{\Theta}_G^r$ to the mining nodes.
		
		\ENDFOR
		
		\RETURN $\boldsymbol{\Theta}_G^{R}$ and
		$\{\boldsymbol{\Theta}_m^{R}\}_{m=1}^{M}$.
		
	\end{algorithmic}
\end{algorithm}
\section{Experiment Setup and Evaluation Method}\label{sec:setup}
\begin{figure*}[t!]
	\centering
	
	\scalebox{0.9}{\sfigure[fig:bnat_acc_m5]{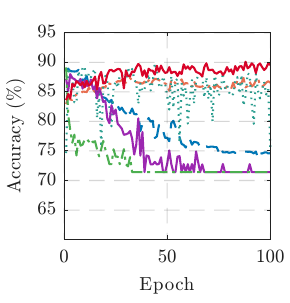}{$M=5$}}%
	\hfill%
	\scalebox{0.9}{\sfigure[fig:bnat_acc_m10]{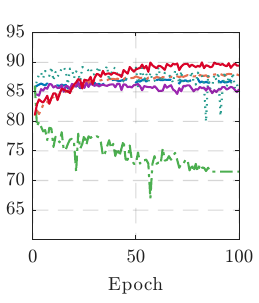}{$M=10$}}%
	\hfill%
	\scalebox{0.9}{\sfigure[fig:bnat_acc_m20]{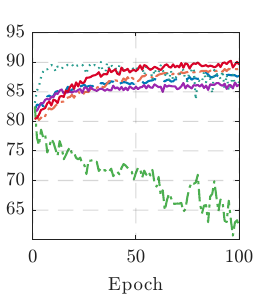}{$M=20$}}%
	\hfill%
	\scalebox{0.9}{\sfigure[fig:bnat_acc_m100]{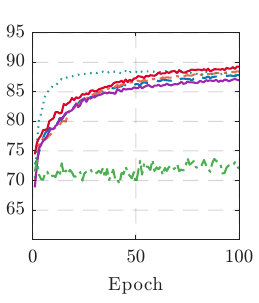}{$M=100$}}%
		
	\scalebox{0.9}{\sfigure[fig:bnat_dist_m5]{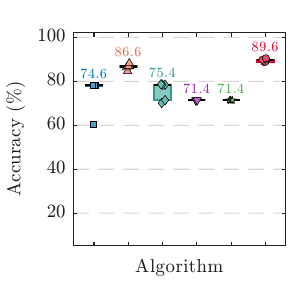}{$M=5$}}%
	\hfill%
	\scalebox{0.9}{\sfigure[fig:bnat_dist_m10]{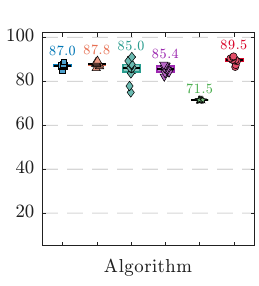}{$M=10$}}%
	\hfill%
	\scalebox{0.9}{\sfigure[fig:bnat_dist_m20]{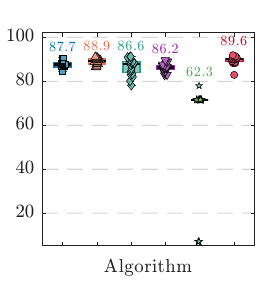}{$M=20$}}%
	\hfill%
	\scalebox{0.9}{\sfigure[fig:bnat_dist_m100]{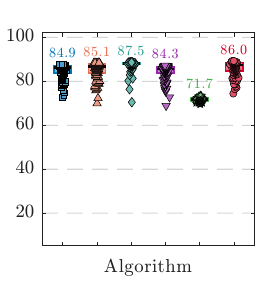}{$M=100$}}%
	
	\vspace{1mm}
	
	\includegraphics[width=0.7\textwidth]{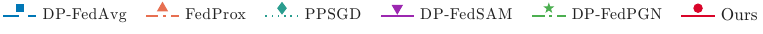}
	
	\caption{Cyberattack detection performance on the BNaT dataset with	different numbers of mining nodes ($\alpha=1.0$ and $\epsilon=5$). (a)--(d) Average detection accuracy across the mining nodes over epochs. (e)--(h) Distribution of the final local detection accuracy across the mining nodes. The numerical labels above the boxplots represent the mean detection accuracy in percentage~(\%).}
	\label{fig:bnat_client_scale}
	
\end{figure*}

\subsection{Datasets}
To evaluate the performance of the proposed cyberattack detection framework, we use two blockchain-specific datasets, i.e., the Blockchain Network Attack Traffic (BNaT) dataset~\cite{khoa2024collaborative} and the Blockchain Transaction-based Attacks (BTAT) dataset~\cite{khoa2025collaborative}. Both datasets were collected from private Ethereum blockchain networks deployed in laboratory environments. BNaT focuses on network-level cyberattacks, while BTAT covers attacks targeting blockchain transactions and smart contracts. Using both datasets allows us to evaluate the proposed framework against cyberattacks at different levels of blockchain systems.%However, they represent cyberattacks at different levels of a blockchain system. In particular, BNaT contains network traffic associated with attacks targeting the blockchain network, whereas BTAT focuses on malicious activities embedded in blockchain transactions and smart contracts. Therefore, using both datasets allows us to evaluate the proposed framework against a diverse range of cyberattacks occurring at both the network and transaction/smart-contract levels.

The BNaT dataset~\cite{khoa2024collaborative} %contains network traffic collected from a private Ethereum blockchain network under both normal and attack conditions. The dataset 
consists of 210,000 samples, including 150,000 normal samples and 60,000 attack samples. The attack samples cover four types of network-level cyberattacks: Brute Password (BP), Denial-of-Service (DoS), Flooding of Transactions (FoT), and Man-in-the-Middle (MitM). These attacks were experimentally performed in the blockchain network, and the resulting network traffic was collected and labeled to represent the corresponding normal and attack states. This dataset allows us to evaluate the the framework's ability to distinguish to distinguish normal blockchain network traffic from different types of network-level attacks.

The BTAT dataset~\cite{khoa2025collaborative} %focuses on attacks targeting blockchain transactions and smart contracts. It 
consists of 302,749 samples, including 152,423 normal samples and 150,326 attack samples. The attack samples cover six types of attacks: DoS with Block Gas Limit (DoS), Overflows and Underflows (OaU), Flooding of Transactions (FoT), Re-entrancy (Re), Delegatecall (DeC), and Function Default Visibility (FDV). These attacks represent different malicious behaviors associated with blockchain transactions and smart-contract execution and were reproduced in a private Ethereum environment. This dataset enables us to further evaluate the proposed framework against attacks occurring within blockchain transactions and smart contracts.

\subsection{Experiment Setup}
The local cyberattack detection model at each mining node is a convolutional neural network (CNN), with two convolutional blocks of $64$ and $128$ filters, each followed by ReLU, max pooling, and dropout, and then a fully connected layer of $64$ neurons and a linear output layer. %For BNaT, the kernel size is $3$, the pooling size is $2$, and the output layer has $5$ neurons. For BTAT, both the kernel size and the pooling size are $4$, and the output layer has $7$ neurons.}
For each dataset, $80\%$ of the data are used for training and the remaining $20\%$ are used for testing. The training data are divided among multiple mining nodes, where each node trains the above model on its own local data and participates in the collaborative learning process. The proposed framework is implemented using PyTorch, and the local models are trained with the cross-entropy loss using the Adam optimizer with a learning rate of $0.001$ and a batch size of $32$. Each mining node performs $5$ local epochs for each of the two optimization stages. After each epoch, the updated local models are evaluated on the entire test set, and the detection accuracy is recorded for performance~evaluation.

\subsection{Evaluation Method}

The confusion matrix~\cite{confusion_matrix1, confusion_matrix2} is used to evaluate the cyberattack detection performance of the considered models in terms of classification accuracy. Let $\mathrm{TP}$, $\mathrm{TN}$, $\mathrm{FP}$, and $\mathrm{FN}$ denote the numbers of true-positive, true-negative, false-positive, and false-negative predictions, respectively. The metrics are defined as
\begin{equation}
	\label{eqn_accuracy}
	\mathrm{Accuracy}
	=
	\frac{\mathrm{TP}+\mathrm{TN}}
	{\mathrm{TP}+\mathrm{TN}+\mathrm{FP}+\mathrm{FN}}.
\end{equation}
%\begin{equation}
%	\label{eqn_precision}
%	\mathrm{Precision}
%	=
%	\frac{\mathrm{TP}}
%	{\mathrm{TP}+\mathrm{FP}},
%\end{equation}
%\begin{equation}
%	\label{eqn_recall}
%	\mathrm{Recall}
%	=
%	\frac{\mathrm{TP}}
%	{\mathrm{TP}+\mathrm{FN}}.
%\end{equation}

After each global epoch, the detection accuracy of each mining node's local model is evaluated using the test dataset. We report the average detection accuracy across mining nodes to evaluate overall performance and examine the distribution of local detection accuracy to assess performance differences among individual mining nodes.
%Since the detection task involves multiple classes, as defined in Section~\ref{sec:proposed_system}-A, precision and recall are computed for each class in a one-vs-rest manner and then macro-averaged over all classes, while accuracy is computed over all testing samples. These metrics are used in the following section to evaluate and compare the cyberattack detection performance of the considered models.

%The proposed framework is implemented using PyTorch. The local models are trained using the Adam optimizer with a learning rate of $0.001$ and a batch size of $32$. Each mining node performs $5$ local epochs for each of the two optimization stages, and the total number of epochs is set to $100$. The Fisher threshold $\tau$ is set to $0.4$, while the constraint coefficients $\lambda_1$ and $\lambda_2$ are set to $0.1$ and $0.05$, respectively. The clipping bound $C_{\mathrm{clip}}$ is set to $0.5$, and the noise multiplier is calculated based on the privacy budget $\epsilon$ and $\delta$ using the RDP accountant. Unless otherwise specified, all mining nodes participate in each epoch.
\begin{figure*}[t!]
	\centering
	
	\scalebox{0.9}{\sfigure[fig:btat_acc_m5]{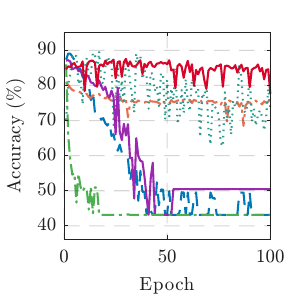}{$M=5$}}%
	\hfill%
	\scalebox{0.9}{\sfigure[fig:btat_acc_m10]{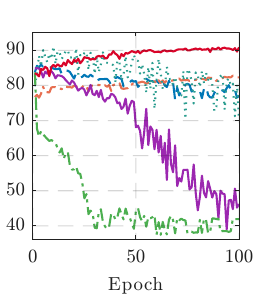}{$M=10$}}%
	\hfill%
	\scalebox{0.9}{\sfigure[fig:btat_acc_m20]{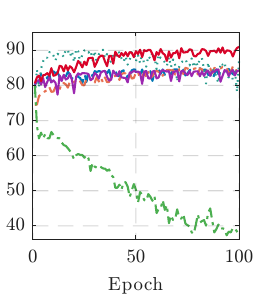}{$M=20$}}%
	\hfill%
	\scalebox{0.9}{\sfigure[fig:btat_acc_m100]{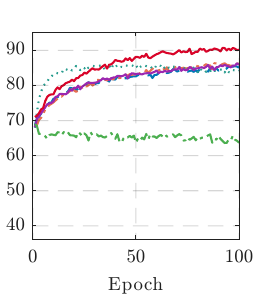}{$M=100$}}%
		
	\scalebox{0.9}{\sfigure[fig:btat_dist_m5]{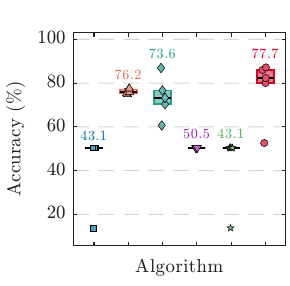}{$M=5$}}%
	\hfill%
	\scalebox{0.9}{\sfigure[fig:btat_dist_m10]{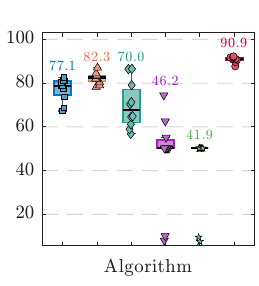}{$M=10$}}%
	\hfill%
	\scalebox{0.9}{\sfigure[fig:btat_dist_m20]{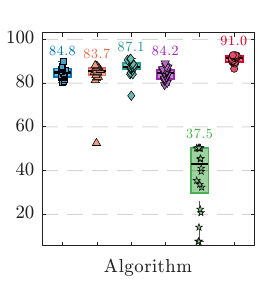}{$M=20$}}%
	\hfill%
	\scalebox{0.9}{\sfigure[fig:btat_dist_m100]{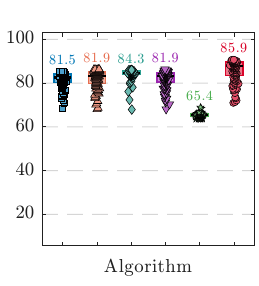}{$M=100$}}%
	
	\vspace{1mm}
	
	\includegraphics[width=0.7\textwidth]{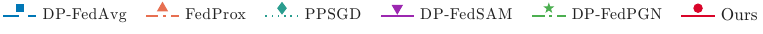}
	
	\caption{Cyberattack detection performance on the BTAT dataset with	different numbers of mining nodes ($\alpha=1.0$ and $\epsilon=5$). (a)--(d) Average detection accuracy across the mining nodes over epochs. (e)--(h) Distribution of the final local detection accuracy across the mining nodes. The numerical labels above the boxplots represent the mean detection accuracy in percentage~(\%).}
	\label{fig:btat_client_scale}
	
\end{figure*}

\section{Performance Evaluation}\label{sec:results}

%In this section, we evaluate the performance of our proposed framework with other state-of-the-art methods such as DP-FedSAM~\cite{shi2023make}, DP-FedAvg~\cite{geyer2017differentially}, DP-FedPGN~\cite{liu2025dp}, FedProx~\cite{li2020federated} and PPSGD~\cite{bietti2022personalization}. To do the experiments, we separate the dataset to different mining nodes and then perform experiments to evaluate the performance with various kinds of mining nodes, different level of heterogeneous in data, different level of noise.

In this section, we compare our framework with several baseline methods, including DP-FedSAM~\cite{shi2023make}, DP-FedAvg~\cite{geyer2017differentially}, DP-FedPGN~\cite{liu2025dp}, FedProx~\cite{li2020federated}, and PPSGD~\cite{bietti2022personalization}. All methods are evaluated using the same experimental settings on the BNaT and BTAT datasets described in Section~\ref{sec:setup}-A. 
% For each dataset, 80\% of the data are used for training and the remaining 20\% are used for testing. The training data are divided among multiple mining nodes, where each mining node trains its cyberattack detection model using its own local data and participates in the collaborative learning process. After each epoch, the updated local models are evaluated using the entire test set, and the detection accuracy is recorded for performance evaluation.
% The proposed framework is implemented using PyTorch. The local models are trained using the Adam optimizer with a learning rate of $0.001$ and a batch size of $32$. Each mining node performs $5$ local epochs for each of the two optimization stages. 
%The Fisher threshold $\tau$ is set to $0.4$, while the constraint coefficients $\lambda_1$ and $\lambda_2$ are set to $0.1$ and $0.05$, respectively. The clipping bound $C_{\mathrm{clip}}$ is set to $0.5$, and 
%The noise multiplier is calculated based on the privacy budget $\epsilon$ and $\delta$ using the RDP accountant. Unless otherwise specified, all mining nodes participate in each epoch.
We evaluate the proposed framework under different experimental settings. The training data are distributed among the mining nodes using a Dirichlet distribution, where the concentration parameter $\alpha$ controls the level of data heterogeneity. A smaller $\alpha$ produces greater differences in the class distributions among the mining nodes, whereas a larger $\alpha$ results in more similar class distributions. First, we change the number of mining nodes to study how it affects the detection performance. Second, we vary $\alpha$ to evaluate the proposed framework under different levels of data heterogeneity. Finally, we use different values of the privacy budget $\epsilon$ to study how DP affects the detection performance. The results of these experiments are presented and discussed in the following~subsections.

\subsection{Detection Performance with Different Numbers of Mining Nodes}
% ============================================================
% BNaT
% ============================================================

% ============================================================
% BTAT
% ============================================================

We first evaluate the detection performance with different numbers of mining nodes. In this experiment, the number of mining nodes $M$ is varied from 5 to 100, while the data heterogeneity and privacy budget are fixed at $\alpha=1.0$ and $\epsilon=5$, respectively. Figs.~\ref{fig:bnat_client_scale} and~\ref{fig:btat_client_scale} present the results on the BNaT and BTAT datasets, respectively. In each figure, subfigures (a)--(d) show the average detection accuracy across all local models over the epochs, while subfigures (e)--(h) show the distribution of the final local detection accuracy across the mining nodes. Together, these results allow us to evaluate both the overall detection performance and the performance of individual mining nodes.

For the BNaT dataset in Fig.~\ref{fig:bnat_client_scale}, the proposed framework consistently achieves high detection accuracy across all considered values of $M$. With $M=5$, our framework converges quickly and reaches approximately 89.6\% accuracy, outperforming the baseline methods while maintaining stable performance after convergence. As $M$ increases to 10 and 20, the performance of most baseline methods improves and the performance gap becomes smaller; however, the average detection accuracy of our framework remains high and stable across the epochs. When $M=100$, several baseline methods achieve closer performance, while the proposed framework remains among the best-performing methods. The local accuracy distributions in Fig.~\ref{fig:bnat_client_scale}(e)--(h) provide further information about the performance of individual mining nodes. The proposed framework generally produces higher and more concentrated local accuracy distributions, whereas some baseline methods show a wider spread or very low accuracy at particular mining nodes. This indicates that the high average accuracy observed in Fig.~\ref{fig:bnat_client_scale}(a)--(d) is also supported by good detection performance across the individual mining nodes. These results suggest that the proposed personalization mechanism helps individual mining nodes maintain good detection performance even when their local data distributions are different.
\begin{figure*}[!t]
	\centering
	
	\scalebox{0.85}{\sfigure{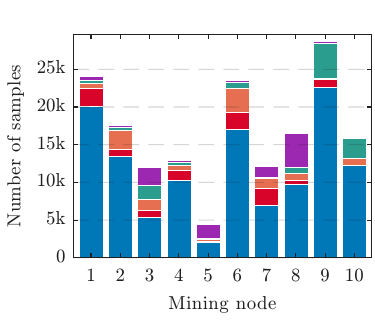}{$\alpha=1.0$}}%
	\hfill%
	\scalebox{0.85}{\sfigure{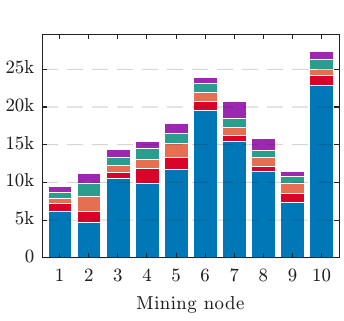}{$\alpha=5.0$}}%
	\hfill%
	\scalebox{0.85}{\sfigure{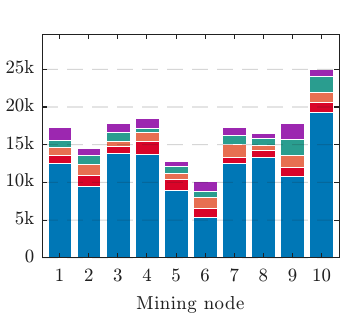}{$\alpha=10.0$}}%
		
	\includegraphics{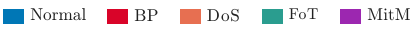}
		
	\scalebox{0.85}{\sfigure{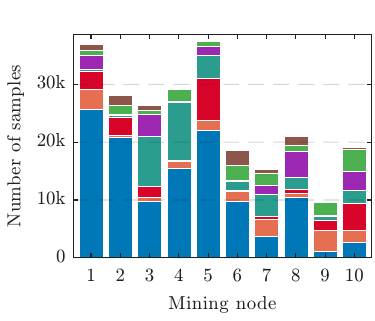}{$\alpha=1.0$}}%
	\hfill%
	\scalebox{0.85}{\sfigure{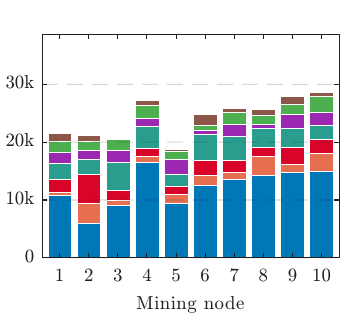}{$\alpha=5.0$}}%
	\hfill%
	\scalebox{0.85}{\sfigure{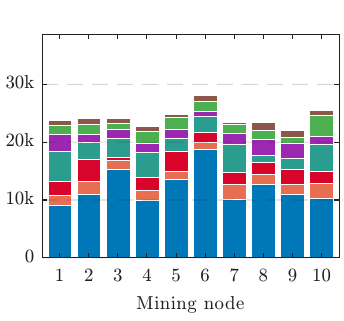}{$\alpha=10.0$}}%
		
	\includegraphics{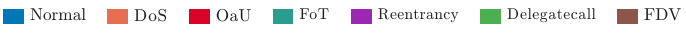}
	
	\caption{Distribution of training samples across mining nodes under different levels of data heterogeneity. (a)--(c) BNaT dataset. (d)--(f) BTAT dataset. Each stacked bar shows the number of samples in each class at a mining node. A smaller $\alpha$ results in greater differences in the class distributions among the mining nodes.}
	\label{fig:data_heterogeneity}
	
\end{figure*}

The results on the BTAT dataset in Fig.~\ref{fig:btat_client_scale} show more noticeable differences among the methods. One possible reason is that BTAT contains more attack classes than BNaT, making it more challenging to learn diverse attack patterns under non-IID data distributions. In such conditions, the noise introduced by DP may further affect the learning process, making it harder to achieve accurate cyberattack detection. With a small number of mining nodes, particularly $M=5$, several baseline methods show large fluctuations or decreases in their average detection accuracy, whereas the proposed framework achieves a final average detection accuracy of 77.7\%. As $M$ increases to 10 and 20, our framework achieves average detection accuracies of 90.9\% and 91.0\%, respectively, while most baseline methods also improve but remain lower. When $M=100$, the performance gap becomes smaller, although the proposed framework continues to provide high detection accuracy. The local accuracy distributions in Fig.~\ref{fig:btat_client_scale}(e)--(h) further show that some baseline methods perform well at certain mining nodes but provide considerably lower accuracy at others. In contrast, the proposed framework maintains high accuracy across most mining nodes with a more consistent distribution. Therefore, the high average detection accuracy of the proposed framework is accompanied by good detection performance across most individual mining nodes. Compared with BNaT, the differences among the methods are more evident on BTAT, suggesting that the proposed personalized learning mechanism can help maintain consistent detection performance across mining nodes under more challenging data~conditions.

Another interesting observation is that the average accuracy curves generally become smoother and more stable as $M$ increases. This behavior can be explained by two factors. First, each point on these curves represents the average detection accuracy across all local models. With a larger number of mining nodes, fluctuations in individual local models have less influence on the average accuracy, resulting in smoother curves. Second, although the privacy budget is fixed at $\epsilon=5$, the noise level applied at each mining node decreases as $M$ increases, as described in Section~\ref{sec:proposed_system}-D. The reduced noise effect can further contribute to more stable model updates. Meanwhile, changing $M$ also changes the amount of data available at each mining node, which can affect local learning and detection performance. Overall, the results on both datasets demonstrate that the proposed framework maintains high and consistent cyberattack detection performance under different numbers of mining nodes.

\subsection{Detection Performance with Different Levels of Data Heterogeneity}
\begin{figure*}[!t]
	\centering
	
	\scalebox{0.85}{\sfigure{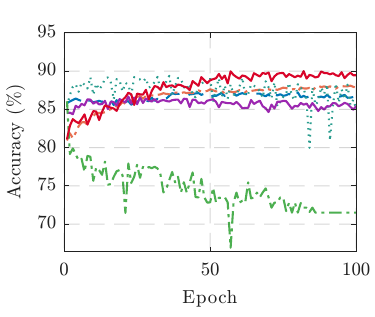}{$\alpha=1.0$}}%
	\hfill%
	\scalebox{0.85}{\sfigure{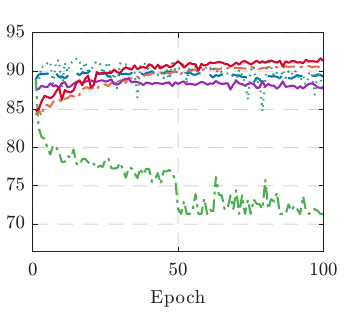}{$\alpha=5.0$}}%
	\hfill%
	\scalebox{0.85}{\sfigure{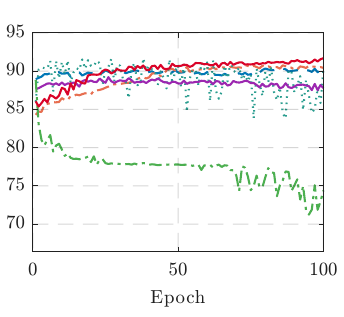}{$\alpha=10.0$}}%
		
	\scalebox{0.85}{\sfigure{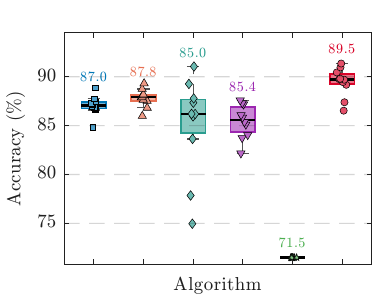}{$\alpha=1.0$}}%
	\hfill%
	\scalebox{0.85}{\sfigure{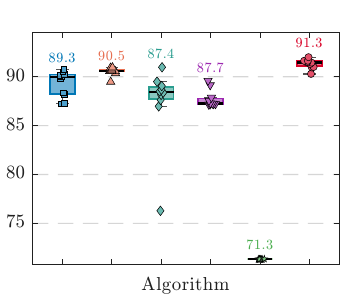}{$\alpha=5.0$}}%
	\hfill%
	\scalebox{0.85}{\sfigure{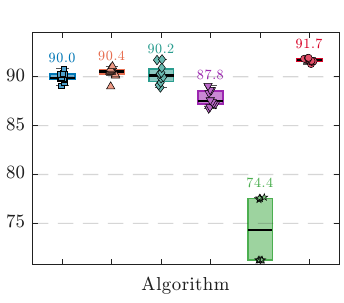}{$\alpha=10.0$}}%
	
	\vspace{1mm}
	
	\includegraphics[width=0.7\textwidth]{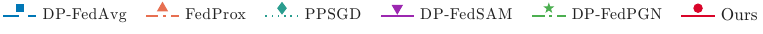}
	
	\caption{Cyberattack detection performance on the BNaT dataset with different levels of data heterogeneity ($M=10$ and $\epsilon=5$). (a)--(c) Average detection accuracy across the mining nodes over epochs. (d)--(f) Distribution	of the final local detection accuracy across the mining nodes. The numerical labels above the boxplots represent the mean detection accuracy in percentage~(\%).}
	\label{fig:bnat_heterogeneity}
\end{figure*}

We next evaluate the detection performance under different levels of data heterogeneity by varying the Dirichlet concentration parameter $\alpha$ from 1.0 to 10.0, while fixing the number of mining nodes at $M=10$ and the privacy budget at $\epsilon=5$. Fig.~\ref{fig:data_heterogeneity} shows the resulting class distributions across the mining nodes for $\alpha=1.0$, $5.0$, and $10.0$. Each stacked bar represents the number of training samples at a mining node, with different colors indicating different classes. For both BNaT and BTAT, the number of samples in each class differs considerably among mining nodes when $\alpha=1.0$. For example, in BNaT, mining node 7 has only 123 FoT samples, while mining node 9 has 4,554, approximately 37 times more. Similarly, in BTAT, mining node 1 has only 329 FoT samples, compared with 9,906 at mining node 4, approximately 30 times more. Large differences can also be observed in other attack classes, such as MitM in BNaT and Reentrancy in BTAT. As $\alpha$ increases to 5.0 and 10.0, the class distributions generally become more balanced across the mining nodes, although some differences remain. These observations confirm that the selected values of $\alpha$ provide different levels of data heterogeneity for evaluating the proposed framework.

%We next evaluate the detection performance under different levels of data heterogeneity by varying the Dirichlet concentration parameter $\alpha$ from 1.0 to 10.0, while fixing the number of mining nodes at $M=10$ and the privacy budget at $\epsilon=5$. Fig.~\ref{fig:data_heterogeneity} shows the resulting class distributions across the mining nodes for $\alpha=1.0$, $5.0$, and $10.0$. For both BNaT and BTAT, the class proportions differ considerably among the mining nodes when $\alpha=1.0$. For example, in BNaT, the proportion of MitM samples ranges from approximately 1\% at mining node 10 to 41\% at mining node 5 when $\alpha=1.0$, while this difference becomes much smaller as $\alpha$ increases. Similarly, in BTAT, the proportion of Normal samples ranges from approximately 12\% at mining node 9 to 70\% at mining node 1 when $\alpha=1.0$. As $\alpha$ increases to 5.0 and 10.0, the class distributions become more similar across the mining nodes. These observations confirm that the selected values of $\alpha$ provide different levels of data heterogeneity for evaluating the proposed framework.

Fig.~\ref{fig:bnat_heterogeneity} shows the detection performance on the BNaT dataset under different levels of data heterogeneity. The curves in Fig.~\ref{fig:bnat_heterogeneity}(a)--(c) represent the average detection accuracy across all local models at each epoch, while Fig.~\ref{fig:bnat_heterogeneity}(d)--(f) shows the distribution of the final local detection accuracy across the mining nodes. When $\alpha=1.0$, the proposed framework gradually improves over the epochs and reaches approximately 89.5\% accuracy, while several baseline methods remain at lower accuracy levels or show larger fluctuations. As $\alpha$ increases to 5.0 and 10.0, the performance of most methods improves because the local class distributions become more similar. The proposed framework also converges faster and achieves approximately 91.3\% and 91.7\% accuracy for $\alpha=5.0$ and $10.0$, respectively. The final local accuracy distributions in Fig.~\ref{fig:bnat_heterogeneity}(d)--(f) further show that our framework maintains high accuracy across the mining nodes. In comparison, some baseline methods show a wider variation in local accuracy, particularly under the more heterogeneous setting.

\begin{figure*}[!t]
	\centering
	
	\scalebox{0.85}{\sfigure{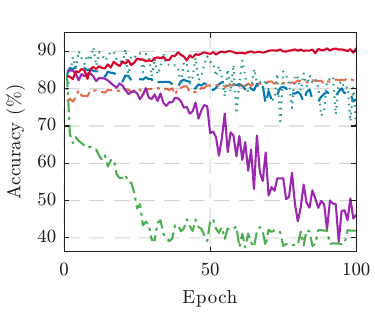}{$\alpha=1.0$}}%
	\hfill%
	\scalebox{0.85}{\sfigure{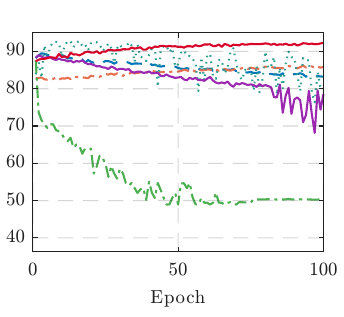}{$\alpha=5.0$}}%
	\hfill%
	\scalebox{0.85}{\sfigure{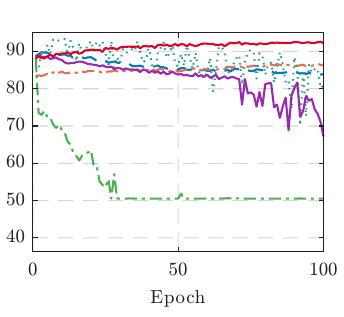}{$\alpha=10.0$}}%
		
	\scalebox{0.85}{\sfigure{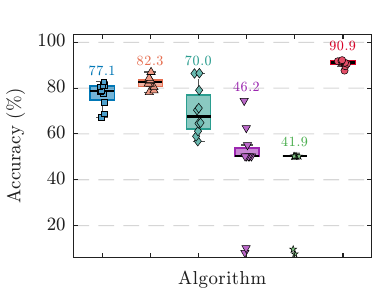}{$\alpha=1.0$}}%
	\hfill%
	\scalebox{0.85}{\sfigure{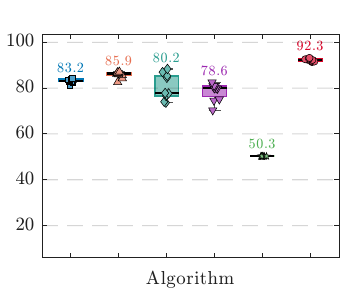}{$\alpha=5.0$}}%
	\hfill%
	\scalebox{0.85}{\sfigure{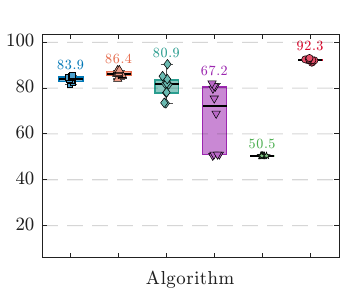}{$\alpha=10.0$}}%
	
	\vspace{1mm}
	
	\includegraphics[width=0.7\textwidth]{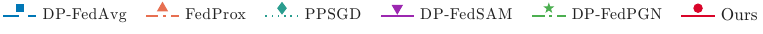}
	
	\caption{Cyberattack detection performance on the BTAT dataset with different levels of data heterogeneity ($M=10$ and $\epsilon=5$). (a)--(c) Average detection accuracy across the mining nodes over epochs. (d)--(f) Distribution	of the final local detection accuracy across the mining nodes. The numerical labels above the boxplots represent the mean detection accuracy in percentage~(\%).}
	\label{fig:btat_heterogeneity}
\end{figure*}

The results on the BTAT dataset in Fig.~\ref{fig:btat_heterogeneity} show a stronger effect of data heterogeneity. At $\alpha=1.0$, the proposed framework reaches approximately 90.9\% accuracy and remains relatively stable, whereas several baseline methods experience considerable performance degradation over the epochs. In particular, some methods show large differences in the final detection accuracy among individual mining nodes, as shown in Fig.~\ref{fig:btat_heterogeneity}(d). When $\alpha$ increases to 5.0 and 10.0, the performance of most methods improves and their local accuracy distributions generally become more concentrated. Nevertheless, the proposed framework consistently achieves approximately 92.3\% accuracy and maintains a narrow distribution of local detection accuracy across the mining nodes. The improvement from $\alpha=1.0$ to larger values is more noticeable for several baseline methods, indicating that their performance is more sensitive to differences in local class distributions.

Overall, the results show that data heterogeneity has a clear impact on cyberattack detection performance, particularly when the class distributions differ considerably among the mining nodes. The proposed framework is less affected by these differences and maintains high detection accuracy across the considered values of $\alpha$. This behavior can be attributed to the Fisher information-based personalization mechanism described in Section~\ref{sec:proposed_system}-B. Instead of relying entirely on the common global model, each mining node preserves the locally important model parameters identified by the Fisher information while incorporating global knowledge into the remaining parameters. This allows the local models to retain knowledge that is important for their own data distributions and helps maintain consistent detection performance when the mining nodes have heterogeneous data.

\subsection{Detection Performance with Different Privacy Budgets}
\begin{figure*}[!t]
	\centering
	
	\scalebox{0.85}{\sfigure{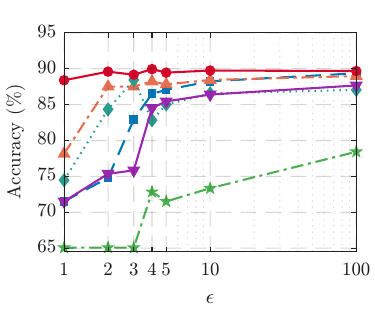}{$\alpha=1.0$}}%
	\hfill%
	\scalebox{0.85}{\sfigure{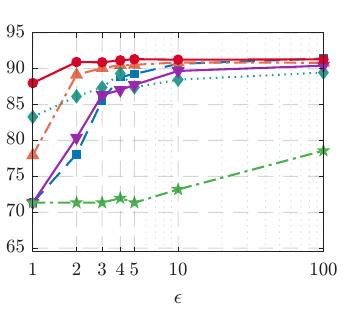}{$\alpha=5.0$}}%
	\hfill%
	\scalebox{0.85}{\sfigure{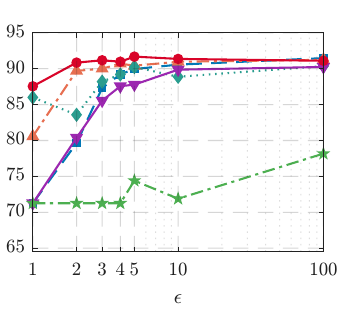}{$\alpha=10.0$}}%
		
	\scalebox{0.85}{\sfigure{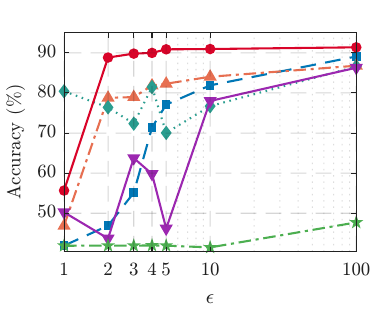}{$\alpha=1.0$}}%
	\hfill%
	\scalebox{0.85}{\sfigure{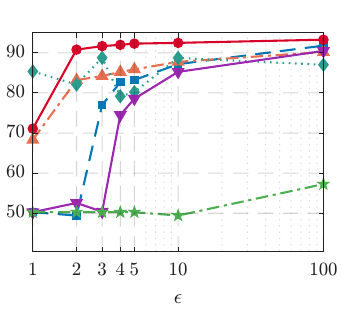}{$\alpha=5.0$}}%
	\hfill%
	\scalebox{0.85}{\sfigure{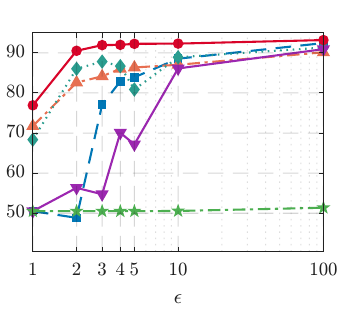}{$\alpha=10.0$}}%
	
	\vspace{1mm}
	
	\includegraphics[width=0.7\textwidth]{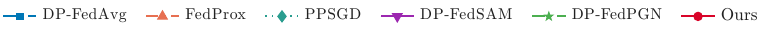}
	
	\caption{Cyberattack detection performance under different privacy budgets with different levels of data heterogeneity ($M=10$).	(a)--(c) BNaT dataset. (d)--(f) BTAT dataset.}
	
	\label{fig:privacy_budget}
\end{figure*}

We finally evaluate the impact of the privacy budget on the detection performance by varying $\epsilon$ from 1 to 100, while fixing the number of mining nodes at $M=10$. To further examine the effect under different levels of data heterogeneity, we conduct the experiments with $\alpha=1.0$, $5.0$, and $10.0$. A smaller $\epsilon$ provides stronger privacy but requires a higher level of noise, which can reduce the utility of the learned models. In contrast, increasing $\epsilon$ reduces the required noise and allows more information from the model updates to be preserved. Fig.~\ref{fig:privacy_budget} shows the average detection accuracy across all local models for different values of $\epsilon$ on the BNaT and BTAT datasets.

For BNaT, the proposed framework maintains relatively high average detection accuracy even under a small privacy budget. As shown in Fig.~\ref{fig:privacy_budget}(a)--(c), at $\epsilon=1$, our framework achieves an average detection accuracy of approximately 88\%, 88\%, and 87\% for $\alpha=1.0$, $5.0$, and $10.0$, respectively. The average accuracy rapidly increases as $\epsilon$ increases and remains around 90--92\% for larger privacy budgets. In comparison, several baseline methods experience a substantial reduction in average accuracy when $\epsilon$ is small and require a larger privacy budget to approach their higher accuracy levels. The results also remain similar across the three values of $\alpha$, indicating that the proposed framework can maintain its detection performance under different levels of data heterogeneity.

The impact of the privacy budget is more pronounced on BTAT, as shown in Fig.~\ref{fig:privacy_budget}(d)--(f). At $\epsilon=1$, the proposed framework achieves an average detection accuracy of approximately 56\%, 71\%, and 77\% for $\alpha=1.0$, $5.0$, and $10.0$, respectively. Although the average accuracy decreases under the strongest privacy setting, particularly when $\alpha=1.0$, it increases rapidly as the privacy budget becomes larger, reaching approximately 89--91\% at $\epsilon=2$ and remaining above 90\% for larger values of $\epsilon$. In contrast, several baseline methods suffer considerably larger reductions in average accuracy at small privacy budgets, particularly when the local data are highly heterogeneous. Their performance gradually recovers as $\epsilon$ increases, showing that the effect of privacy noise becomes less significant under weaker privacy requirements.

Overall, these results demonstrate the privacy--utility trade-off in privacy-preserving federated cyberattack detection. Stronger privacy generally reduces detection accuracy because more noise is required to protect the model updates, while increasing the privacy budget improves model utility. However, the proposed framework is less sensitive to this trade-off than the baseline methods and achieves high detection accuracy over a wide range of privacy budgets. This advantage is particularly important when strong privacy and heterogeneous local data are considered simultaneously. By preserving locally important parameters through Fisher information-based personalization, the proposed framework reduces the dependence of each local model on the noisy global knowledge and therefore maintains more useful local knowledge under stronger privacy protection.

\section{Conclusion}\label{sec:conclusion}
In this paper, we proposed a privacy-preserving personalized federated learning framework for cyberattack detection in blockchain networks. Our proposed framework aims to address two main challenges: different data distributions among mining nodes and privacy risks during collaborative learning. To handle data heterogeneity, we used Fisher information to measure the importance of model parameters at each mining node. Based on this information, each node selectively combines local and global model parameters to preserve important local knowledge while benefiting from shared knowledge. We also applied DP by adding Gaussian noise to shared model updates to protect sensitive information.
We evaluated our proposed framework using two blockchain datasets, BNaT and BTAT. We conducted experiments with different numbers of mining nodes, data heterogeneity levels, and privacy budgets. The experimental results showed that our framework achieved high detection accuracy under different settings and generally outperformed the compared methods. The results also showed that our approach helped mining nodes maintain good detection performance even when their local data distributions were different. These findings demonstrate that our proposed framework can improve cyberattack detection in blockchain networks while protecting sensitive information. In future work, we plan to investigate adaptive privacy mechanisms to further improve the balance between privacy protection and detection accuracy. We also aim to evaluate our framework in larger blockchain networks with more complex cyberattacks.

%\appendix
%\input{source/appendix}

\bibliographystyle{IEEEtran}
\bibliography{references}

\end{document}